\documentclass[a4paper]{amsart}

\usepackage[utf8]{inputenc}
\usepackage[T1]{fontenc}
\usepackage{amsmath,amssymb,amsthm,mathtools,mathrsfs}
\usepackage[initials,nobysame,alphabetic]{amsrefs}
\usepackage{mathpazo}
\usepackage{booktabs,array,multirow}
\usepackage{microtype}
\usepackage{float}
\usepackage{graphicx,xcolor}
\usepackage{quantikz}
\usepackage{hyperref}
\hypersetup{hidelinks}

\newtheorem{theorem}{Theorem}
\newtheorem{proposition}[theorem]{Proposition}

\newcommand{\E}{\mathbb E}
\newcommand{\Q}{\mathbb Q}
\newcommand{\R}{\mathbb R}
\newcommand{\C}{\mathbb C}
\newcommand{\cH}{\mathcal H}
\newcommand{\cR}{\mathcal R}
\newcommand{\ip}[2]{\left\langle #1,#2\right\rangle}
\newcommand{\norm}[1]{\left\lVert #1\right\rVert}
\newcommand{\dd}{\,\mathrm d}

\title{Feynman--Kac forward--backward interference for quantum option pricing}
\author{Boualem Djehiche}
\address{KTH Royal Institute of Technology}
\email{boualem@kth.se}
\thanks{Corresponding author: Boualem Djehiche.}
\author{Bj\"orn L\"ofdahl}
\address{SEB}
\email{bjorn.lofdahl@seb.se}
\date{December 4, 2026}
\keywords{Quantum computing, option pricing, partial differential equations}

\begin{document}

\begin{abstract}
We study quantum option pricing using the forward and backward forms of the Feynman--Kac formula. By conditioning at an intermediate date, the option value can be expressed as a pairing between a discounted forward distribution and a backward continuation value. We construct a quantum circuit that retains both evolutions in superposition and estimates their pairing by interference.

For European puts and calls, put--call parity allows us to work with the common time value, which vanishes as the spot tends to zero or infinity. Subtracting intrinsic value introduces a Dirac source, which we remove by a Green-function correction. We approximate the remaining pricing equation by a Fourier series and apply Schr\"odingerization to solve it using a quantum circuit. We show that, with a continuous auxiliary coordinate and exact propagation, the interference measurement recovers the option price given by the Fourier approximation for any choice of intermediate date.

For a Black--Scholes put, we compare the prices obtained from Qrisp statevector simulations with those obtained by solving the same equations directly on the auxiliary grid, by solving the Fourier pricing equation without the auxiliary coordinate, and by the Black--Scholes formula. This separates errors due to the circuit, the auxiliary grid and the Fourier approximation.

\end{abstract}

\maketitle
\section{Introduction}
\label{sec:intro}

A European option can be valued either by propagating its payoff backward from maturity or by propagating the discounted risk-neutral law forward from the initial state. By the tower property, the same option value is obtained by pairing the two solutions at any intermediate date, which we call the meeting time. Quantum Monte Carlo methods prepare probability distributions and payoff encodings and use amplitude estimation to recover expected payoffs \cites{RebentrostEtAl2018,Stamatopoulos2020}. Quantum PDE methods approximate the pricing evolution, including variational approaches to the Feynman--Kac equation \cites{FontanelaJacquierOumgari2021,AlghassiEtAl2022}. Gonzalez-Conde et al.~\cite{GonzalezCondeEtAl2023} construct a unitary dilation of the Black--Scholes propagator in Fourier space using an additional qubit. More recently, Schr\"odingerization of the Kolmogorov forward equation has been used to propagate the risk-neutral distribution and recover a terminal payoff expectation with a SWAP test \cite{GuseynovEtAl2026}. Guseynov et al.~\cite{GuseynovLiuPunVaidya2026} develop a Schr\"odingerization-based pricing method for local- and stochastic-volatility models, using a Hadamard test and amplitude estimation to recover selected option values.

This forward--backward pairing has already been used in quantum pricing. Miyamoto and Kubo \cite{MiyamotoKubo2022} pair a solution of a finite-difference pricing equation with a distribution prepared from the transition law at the meeting time. Kubo et al.~\cite{KuboEtAl2023} use variational quantum evolution and a SWAP test to estimate the pairing. In our approach, we calculate part of the option price analytically and use a quantum circuit to calculate the remaining contribution. This contribution can be negative even when the option price is positive. The standard SWAP test measures the squared magnitude of the overlap, losing its sign. We propagate the two endpoint states under the same finite pricing generator and its adjoint in superposition, and recover their signed pairing by interference in a common auxiliary region.

To calculate the option price on a finite quantum register, we need a suitable approximation of the pricing equation. Fourier differentiation is attractive because derivatives are diagonal in Fourier space, but a finite Fourier grid periodically identifies the two ends of the computational interval.  A put does not have matching financial tails: near zero spot it approaches the discounted strike, while at large spot it approaches zero.  Periodic continuation therefore imposes an economically incorrect boundary identification.

Put--call parity allows us to formulate the pricing equation in terms of the common time value. The time value vanishes as the spot approaches either zero or infinity, making it suitable for a periodic Fourier approximation. Subtracting intrinsic value introduces a Dirac source at the forward at-the-money point. We remove this source by a Green-function correction and solve the resulting equation with a regularized source.

Schr\"odingerization provides a unitary realization of a nonunitary finite pricing evolution \cites{JinLiuYuPRA2023,JinLiuYuPRL2024,HuJinLiuZhang2024}. The method extends the state by an auxiliary coordinate $p$, initialized with an exponentially decaying warp. Fourier transformation in $p$ introduces its dual variable $\eta$, in which the enlarged evolution is generated by a Hermitian operator and can therefore be propagated unitarily. Transforming back to $p$ and restricting to an appropriate recovery region recovers the original finite pricing evolution, up to a known normalization.

We apply Schr\"odingerization to the infinitesimal generator of the Fourier-discretized pricing equation and its adjoint. We recover both solutions in the same auxiliary region. For a time-independent generator, we show that with a continuous auxiliary coordinate and exact propagation, the option price given by the Fourier approximation can be recovered from their interference at any meeting time. In the numerical experiments, we study how the calculated price varies with the meeting time.

The paper is organized as follows.  Section~\ref{sec:fk} derives the forward--backward Feynman--Kac formula, explains how to test the composition property, and includes running payouts.  In Section~\ref{sec:parity}, we choose a Fourier representation of option time value and show that a remaining singularity can be removed by a localized Green lift. In Section~\ref{sec:quantum}, we apply Schr\"odingerization to that finite problem, derive the interference measurement used to recover the option value, and give the circuit used in the numerical experiments. In Section~\ref{sec:numerics}, we perform numerical experiments to test meeting-time invariance and convergence.

\section{Forward--backward Feynman--Kac duality}
\label{sec:fk}

\subsection{The discounted Feynman--Kac representation}

A European claim may pay a terminal amount but does not make payments before maturity. Let $(\Omega,\mathcal F,(\mathcal F_t)_{t\geq0},\Q)$ denote a probability space that supports a Brownian motion $W$, where $\Q$ is the risk-neutral measure. Suppose that, under $\Q$,  the underlying asset follows the dynamics
\begin{equation}
  \dd S_t=r(t)S_t\dd t+\sigma(t,S_t)S_t\dd W_t,
  \qquad S_0=x_0>0,
  \label{eq:sde}
\end{equation}
where the short rate $r$ is deterministic and the local volatility $\sigma$ is globally Lipschitz continuous and bounded. For a smooth function $h(t,x)$, the infinitesimal generator $\mathcal L$ of the diffusion process $(S_t)_t$ satisfying \eqref{eq:sde}, acting on its spatial variable at fixed time, reads
\begin{equation}
  [\mathcal L_t h](t,x)
  =\frac12\sigma^2(t,x)x^2 h_{xx}(t,x)+r(t)x h_x(t,x).
  \label{eq:diffusiongenerator}
\end{equation}
The discounted generator $A_t=\mathcal L_t-r(t)I$ therefore acts on a test function $h(t,x)$ as
\begin{equation}
  [A_t h](t,x)
  =\frac12\sigma^2(t,x)x^2 h_{xx}(t,x)
   +r(t)x h_x(t,x)-r(t)h(t,x).
\end{equation}

For a terminal payoff function $\Phi(\cdot)$ at time $T$ and a running payout rate $f(t,x)$, the price $v(t,x)$ of the option at time $t$ solves the generalized backward pricing equation
\begin{equation}
  \partial_t v(t,x)
  +[A_t v](t,x)
  +f(t,x)=0,
  \qquad v(T,x)=\Phi(x).
  \label{eq:backwardpde}
\end{equation}
For constant volatility this is the Black--Scholes--Merton equation with a running payout \cites{BlackScholes1973,Merton1973}.

The probabilistic representation of $v(t,x)$ is given by the celebrated Feynman--Kac formula \cites{Kac1949,KaratzasShreve1991}
\begin{equation}
  v(t,x)=\E^{\Q}\!\left[
    D(t,T)\Phi(S_T)
    +\int_t^T D(t,u)f(u,S_u)\dd u
    \;\middle|\; S_t=x
  \right],
  \label{eq:generalizedfk}
\end{equation}
where
\begin{equation}
  D(t,u)=\exp\!\left(-\int_t^u r(\zeta)\dd\zeta\right).
  \label{eq:discountfactor}
\end{equation}
The familiar terminal-payoff problem is recovered when $f\equiv0$.

To make the evolution between dates explicit, define the discounted pricing propagator, for $t\leq u$, by
\begin{equation}
  [P_{t,u}\varphi](t,x)
  =\E^{\Q}\!\left[
    D(t,u)\varphi(u,S_u)\;\middle|\;S_t=x
  \right].
  \label{eq:propagator}
\end{equation}
Here $\varphi$ is a function of time and state, and the propagator evaluates it at the later date $u$.  A state-only function $h(x)$, such as the terminal payoff $\Phi(\cdot)$, is identified with the time-independent function $h(u,x)=h(x)$.  The brackets denote operator action; $(t,x)$ gives the time and state of the conditional valuation.  In this notation, the generalized Feynman--Kac formula becomes the pointwise Duhamel relation
\begin{equation}
  v(t,x)
  =[P_{t,T}\Phi](t,x)
  +\int_t^T[P_{t,u}f](t,x)\dd u.
  \label{eq:duhamel}
\end{equation}
Both the terminal payoff and the running payout are therefore evolved by the same family of operators.  This allows the valuation of the option price to be split at an arbitrary intermediate date.

\subsection{Meeting the forward and backward solutions}

Fix $t\leq s\leq T$.  The tower property of conditional expectation gives the composition property
\begin{equation}
  P_{t,s}P_{s,u}=P_{t,u},
  \qquad t\leq s\leq u.
  \label{eq:composition}
\end{equation}
Splitting the integral in \eqref{eq:duhamel} at $s$ and using \eqref{eq:composition} yields
\begin{equation}
  v(t,x)
  =[P_{t,s}v](t,x)
  +\int_t^s[P_{t,u}f](t,x)\dd u.
  \label{eq:generalizedsplit}
\end{equation}
The first term is the value at $t$ of all payments due from $s$ onward.  The integral accounts for payouts between $t$ and $s$.  Equation \eqref{eq:generalizedsplit} is just the tower property of conditional expectation applied to the two parts of the cash flow.

We now write this split as a pairing between a forward measure and a backward value.  For a finite measure $q$ and test functions $\varphi(x)$ and $\phi(t,x)$, set
\begin{equation}
  \ip{q}{\varphi}=\int \varphi(x)\,q(\dd x),
  \qquad
  \ip{P_{t,s}^*q}{\phi}=\int[P_{t,s}\phi](t,x)\,q(\dd x).
  \label{eq:measureadjoint}
\end{equation}
Starting from $x_0$, define the adjoint-forward state
\begin{equation}
  q_s=P_{0,s}^*\delta_{x_0},
  \label{eq:forwardstate}
\end{equation}
where $\delta_{x_0}$ is the Dirac measure at $x_0$.  For any bounded measurable function $\varphi$,
\begin{equation}
  \ip{q_s}{\varphi}
  =[P_{0,s}\varphi](0,x_0)
  =\E^{\Q}\!\left[
     D(0,s)\varphi(S_s)\;\middle|\;S_0=x_0
  \right].
  \label{eq:forwardinterpretation}
\end{equation}
In particular, $\ip{q_s}{1}=D(0,s)$. Thus, $q_s$ is the discounted law, which is not a probability measure in general.  In weak form its evolution is the adjoint-forward equation
\begin{equation}
  \partial_s q_s=A_s^*q_s,
  \qquad q_0=\delta_{x_0}.
  \label{eq:forwardpde}
\end{equation}
When $q_s$ has a density $\rho(s,x)$ w.r.t. $dx$, this equation reads
\begin{equation}
  \partial_s\rho(s,x)
  =\frac12\partial_{xx}\!\left(\sigma^2(s,x)x^2\rho(s,x)\right)
   -\partial_x\!\left(r(s)x\rho(s,x)\right)
   -r(s)\rho(s,x).
  \label{eq:forwarddensitypde}
\end{equation}
The forward and backward equations therefore involve the same discounted generator and its adjoint.

At time $s$, let $b_s(x)=v(s,x)$ denote the continuation value.  Taking $t=0$ and $x=x_0$ in \eqref{eq:generalizedsplit}, and using \eqref{eq:forwardinterpretation}, gives the generalized forward--backward meeting identity
\begin{equation}
  \mu:=v(0,x_0)
  =\ip{q_s}{b_s}
   +\int_0^s[P_{0,u}f](0,x_0)\dd u,
  \qquad 0\leq s\leq T.
  \label{eq:generalizedmeeting}
\end{equation}
The first term is the expected discounted continuation value at time $s$. The integral accounts for payments made before $s$. Their sum is independent of the choice of $s$.

The backward PDE \eqref{eq:backwardpde} and the forward equation \eqref{eq:forwardpde} imply, whenever the pairing can be differentiated,
\begin{equation}
  \begin{aligned}
    \frac{\dd}{\dd s}\ip{q_s}{b_s}
    &=\ip{A_s^*q_s}{b_s}
      -\ip{q_s}{A_s b_s}-[P_{0,s}f](0,x_0)\\
    &=-[P_{0,s}f](0,x_0).
  \end{aligned}
  \label{eq:meetingbalance}
\end{equation}
The two generator terms cancel.  The pairing decreases only by the running payout accumulated at the cut, exactly as in \eqref{eq:generalizedmeeting}.

For the terminal-payoff problem where $f\equiv0$, the continuation value simplifies to $b_s(x)=[P_{s,T}\Phi](s,x)$, and the balance law says that the pairing is constant.  We obtain
\begin{equation}
  \mu
  =\ip{q_s}{b_s}
  =\ip{P_{0,s}^*\delta_{x_0}}{P_{s,T}\Phi},
  \qquad 0\leq s\leq T.
  \label{eq:dualpairing}
\end{equation}
At $s=0$, the identity gives the backward option value; at $s=T$ it gives the discounted expected payoff. At intermediate dates, both the forward distribution and the continuation value must be computed.

The identity is exact, but a numerical approximation $(\widetilde P_{t,s}, \,0\le t\le s\le T)$ of the true propagator $(P_{t,s}, \,0\le t\le s\le T)$ need not satisfy the composition property.  Define
\begin{equation}
  \widetilde\mu(s)
  =[\widetilde P_{0,s}\widetilde P_{s,T}\Phi](0,x_0),
  \label{eq:approxmeeting}
\end{equation}
and for $ 0\leq s\leq T$, let
\begin{equation}\label{eq:defect}
    \widetilde\mu(s)-\widetilde\mu(0) =\left[
       \bigl(\widetilde P_{0,s}\widetilde P_{s,T}
             -\widetilde P_{0,T}\bigr)\Phi
       \right](0,x_0).
\end{equation}
The residual \eqref{eq:defect} can be estimated numerically and used as a test of the approximate propagation.

\section{A Fourier representation}
\label{sec:parity}

A Fourier approximation on a bounded interval imposes periodic boundary conditions. European put and call prices do not satisfy these conditions because their values have different limits at low and high spot prices. We therefore transform the pricing problem using the put--call parity before applying the Fourier approximation. Fourier differentiation is attractive for diffusion generators because derivatives become diagonal in Fourier space.

\subsection{Put--call parity and time-value}

Let $\tau=T-t$ and define the discounted strike
\begin{equation}
  B(\tau)=K D(T-\tau,T).
\end{equation}
At calendar time $t=T-\tau$, let $x>0$ denote the
current spot value. We introduce the parity coordinate
$y$ through the relation
\begin{equation}
  x=B(\tau)e^y.
\end{equation}
The put and call values, normalized by the discounted strike $B(\tau)$, are then given by
\begin{equation}
\begin{aligned}
  \pi_P(\tau,y)
  &=\E^\Q\!\left[
    \left(1-\frac{S_T}{K}\right)^+
    \,\middle|\,
    S_{T-\tau}=B(\tau)e^y
  \right],\\
  \pi_C(\tau,y)
  &=\E^\Q\!\left[
    \left(\frac{S_T}{K}-1\right)^+
    \,\middle|\,
    S_{T-\tau}=B(\tau)e^y
  \right].
\end{aligned}
\end{equation}
For fixed $\tau$, the risk-neutral dynamics and the
definition of $B(\tau)$ give
\begin{equation}
  \frac{S_T}{K}
  =\exp\!\left(
    y-\frac12\int_{T-\tau}^T \sigma^2(u,S_u)\dd u
    +\int_{T-\tau}^T \sigma(u,S_u)\dd W_u
  \right),
\end{equation}
conditional on $S_{T-\tau}=B(\tau)e^y$.
Since $\sigma$ is assumed to be bounded, the two integral terms remain
bounded in probability as $y$ varies. Hence $S_T/K$
tends to zero or infinity in probability as
$y\to-\infty$ or $y\to+\infty$, respectively.
Since the normalized put payoff is bounded,
\begin{equation}
  \lim_{y\to-\infty}\pi_P(\tau,y)=1,
  \qquad
  \lim_{y\to+\infty}\pi_P(\tau,y)=0.
  \label{eq:puttails}
\end{equation}

A finite Fourier representation with periodic boundary conditions cannot satisfy both limits simultaneously. Carr and Madan \cite{CarrMadan1999} use both exponential damping of call prices and Fourier transforms of option time value in log strike. Related transform methods use Fourier-cosine expansions or analytically tractable control variates \cites{FangOosterlee2008,JoshiYang2011}. Here we formulate a pricing equation for the common time value in a log-spot coordinate normalized by the discounted strike.

In the normalized coordinate, put--call parity
reads \cites{BlackScholes1973,Merton1973}
\begin{equation}
  \pi_P(\tau,y)-\pi_C(\tau,y)=1-e^y,
  \label{eq:normparity}
\end{equation}
which implies that the two options have the same
time value. Write $I_P(y)=(1-e^y)^+$ and $I_C(y)=(e^y-1)^+$ for the normalized intrinsic values, with $\kappa=P$ or $C$ denoting the put or call. Following Carr and Jarrow
\cite{CarrJarrow1990}, we define the common time-value $\vartheta$ by
\begin{equation}
  \vartheta(\tau,y)
  =\pi_P(\tau,y)-I_P(y)
  =\pi_C(\tau,y)-I_C(y).
  \label{eq:thetadef}
\end{equation}
It follows that
\begin{equation}
  \vartheta(0,y)=0,
  \qquad
  \lim_{y\to\pm\infty}\vartheta(\tau,y)=0,
  \label{eq:thetatails}
\end{equation}
for each fixed $\tau$. The vanishing tails make
$\vartheta$ suitable for a periodic Fourier
representation on a sufficiently large interval.

Let $v(t,x)$ denote the monetary value of either
the put or the call, as in Section~\ref{sec:fk},
and let $\pi$ denote the corresponding normalized
value $\pi_P$ or $\pi_C$. Thus,
\begin{equation}
  v(T-\tau,x)=B(\tau)\pi(\tau,y),
  \qquad
  y=\log\frac{x}{B(\tau)}.
\end{equation}
For $f=0$, the backward pricing equation
\eqref{eq:backwardpde} gives
\begin{equation}
  -\partial_t v(t,x)
  =\frac12\sigma^2(t,x)x^2v_{xx}(t,x)
  +r(t)xv_x(t,x)-r(t)v(t,x).
\end{equation}
Define
\begin{equation}
  \widehat\sigma(\tau,y)
  =\sigma\!\left(T-\tau,B(\tau)e^y\right),
  \qquad
  \alpha(\tau,y)=\frac12\widehat\sigma^2(\tau,y).
\end{equation}
Since $B'(\tau)=-r(T-\tau)B(\tau)$, the chain rule gives the following identities at $t=T-\tau$ and $x=B(\tau)e^y$. Derivatives of $v$ are taken in the original coordinates $(t,x)$, while derivatives of $\pi$ are taken in $(\tau,y)$:
\begin{align}
  -\partial_t v
  &=B(\tau)\left[
    \pi_\tau+r(T-\tau)\pi_y-r(T-\tau)\pi
  \right],\\
  xv_x&=B(\tau)\pi_y,\\
  x^2v_{xx}&=B(\tau)(\pi_{yy}-\pi_y).
\end{align}
Substitution into the backward pricing equation
then yields
\begin{equation}
  \partial_\tau\pi
  =\alpha(\tau,y)(\pi_{yy}-\pi_y).
  \label{eq:paritypde}
\end{equation}
Thus the parity coordinate removes the explicit
short-rate terms from the pricing equation.

The subtraction in \eqref{eq:thetadef} removes the non-periodic intrinsic value but leaves its known kink at $y=0$.  Let $h(y)=(1-e^y)^+$.  Away from the origin, $h_{yy}-h_y=0$, while $h_y$ jumps from $-1$ to $0$ at $y=0$.  Hence, distributionally,
\begin{equation}
  h_{yy}-h_y=\delta_0.
\end{equation}
Applying this identity to \eqref{eq:thetadef} gives
\begin{equation}
  \partial_\tau\vartheta
  =\alpha(\tau,y)(\vartheta_{yy}-\vartheta_y)
  +\alpha(\tau,0)\delta_0,
  \qquad
  \vartheta(0,y)=0.
  \label{eq:paritysource}
\end{equation}
The source at the forward at-the-money point also has a probabilistic interpretation: by Tanaka's formula, the common time value is half the conditional expected local time accumulated at level one by the underlying normalized forward-price martingale \cites{CarrJarrow1990,KaratzasShreve1991}. We first regularize the Dirac source.

\subsection{Localized Green lifting}
\label{sec:green}

Consider the interval $[-L,L)$ and let $\vartheta_L$ denote the periodic represented problem on
\begin{equation}
  \mathbb T_L=\R/(2L\mathbb Z).
\end{equation}
The difference between this periodic represented problem and the original financial problem is a representation error, which is tested separately in Section~\ref{sec:numerics}.

Write
\begin{equation}
  \mathcal B=\partial_{yy}-\partial_y,
  \qquad
  k_n=\frac{\pi n}{L}.
\end{equation}
We use the Fourier convention
\begin{equation}
  \widehat f_n
  =\frac{1}{2L}\int_{-L}^{L}f(y)e^{-ik_ny}\dd y,
  \qquad
  f(y)=\sum_{n\in\mathbb Z}\widehat f_n e^{ik_ny}.
  \label{eq:fourierconvention}
\end{equation}
Payoff discontinuities and kinks affect the convergence of numerical pricing schemes; remedies include smoothing, projection and spectral domain decomposition \cites{PooleyVetzalForsyth2003,ChenShenYu2012}. We remove the singular source analytically, following the principle of singularity subtraction in spectral methods \cite{Boyd2001}.

For a fixed physical scale $\ell>0$, define the periodic heat mollifier by
\begin{equation}
  \widehat\rho_{\ell,L,n}
  =\frac{1}{2L}e^{-\ell^2k_n^2}.
  \label{eq:rhomollifier}
\end{equation}
The mean-zero Green lift $\psi_{\ell,L}$ is defined through
\begin{equation}
  \mathcal B\psi_{\ell,L}=\rho_{\ell,L}-\delta_0.
  \label{eq:greenlift}
\end{equation}
Its Fourier coefficients are
\begin{equation}
  \widehat\psi_{\ell,L,0}=0,
  \qquad
  \widehat\psi_{\ell,L,n}
  =\frac{1-e^{-\ell^2k_n^2}}
  {2L(k_n^2+ik_n)},
  \quad n\ne0.
  \label{eq:greenfourier}
\end{equation}

\begin{proposition}[Localized source regularization]
\label{prop:green}
Set
\begin{equation}
  \vartheta_L=\psi_{\ell,L}+w_\ell.
\end{equation}
Then the periodic representation of \eqref{eq:paritysource} is equivalent to
\begin{equation}
  \partial_\tau w_\ell
  =\alpha(\tau,y)\mathcal B w_\ell
  +\alpha(\tau,y)\rho_{\ell,L}(y),
  \qquad
  w_\ell(0,y)=-\psi_{\ell,L}(y).
  \label{eq:localizedresidual}
\end{equation}
\end{proposition}

\begin{proof}
Using \eqref{eq:greenlift},
\[
\alpha\mathcal B\psi_{\ell,L}+\alpha(\tau,0)\delta_0
=\alpha(\rho_{\ell,L}-\delta_0)+\alpha(\tau,0)\delta_0.
\]
Since $\alpha(\tau,y)\delta_0=\alpha(\tau,0)\delta_0$ distributionally, the Dirac terms cancel.
\end{proof}

The Green lift removes the Dirac source from the equation for $w_\ell$. For constant volatility the new source is smooth. Under local volatility its smoothness also depends on the volatility function. The sum $\psi_{\ell,L}+w_\ell$ is independent of $\ell$.  For an initial spot $x_0$, let
\begin{equation}
  y_0=\log\frac{x_0}{B(T)}.
\end{equation}
The option price in the periodic approximation is then
\begin{equation}
  v_L(0,x_0)
  =B(T)\left[
    I_\kappa(y_0)
    +\psi_{\ell,L}(y_0)
    +w_\ell(T,y_0)
  \right].
  \label{eq:financialreconstruction}
\end{equation}
We next construct a quantum estimator for the residual
value $w_\ell(T,y_0)$.

\section{Schr\"odingerization and forward–backward interference}
\label{sec:quantum}

The option value is calculated by pairing a backward continuation value with an adjoint-forward state. Nonunitary evolution can be realized through linear combinations of Hamiltonian simulations \cites{AnLiuLin2023,AnChildsLin2026} or through Schr\"odingerization, which gives a unitary dilation on an enlarged Hilbert space \cites{JinLiuYuPRA2023,JinLiuYuPRL2024,HuJinLiuZhang2025}. Schr\"odingerization has also been applied to Fokker--Planck equations \cite{JinLiuYuFP2026}. We use it to realize the pricing generator and its adjoint on the same auxiliary space. The two states are prepared in superposition, propagated to a common meeting time, and measured through interference.

We consider a time-independent finite-dimensional infinitesimal generator $A$, as obtained in the constant-volatility example. Write
\begin{equation}
  A=H_1-iH_2,
  \qquad
  H_1=\frac{A+A^\dagger}{2},
  \qquad
  H_2=\frac{i(A-A^\dagger)}{2}.
  \label{eq:Hdecomp}
\end{equation}
Both $H_1$ and $H_2$ are Hermitian.  Introduce an auxiliary coordinate $p\in\R$ with normalized warp
\begin{equation}
  \phi(p)=e^{-|p|},
  \qquad
  \int_{\R}|\phi(p)|^2\dd p=1,
\end{equation}
and Fourier-dual coordinate $\eta$.  We use the continuous convention
\begin{equation}
  \widehat\chi(\eta)
  =\int_{\R}\chi(p)e^{-i\eta p}\dd p.
  \label{eq:petaFourier}
\end{equation}
After Fourier transformation in $p$, the backward and adjoint-forward enlarged evolutions are generated by
\begin{equation}
  \cH_B(\eta)=\eta H_1+H_2,
  \qquad
  \cH_F(\eta)=\eta H_1-H_2.
  \label{eq:HBHF}
\end{equation}
For every real $\eta$ these operators are Hermitian.  Let $W_B(\tau)$ and $W_F(\tau)$ denote the corresponding enlarged unitary propagators over a duration $\tau\ge0$.  Define reflection of an auxiliary Fourier-space wavefunction by
\begin{equation}
  [\cR_\eta\chi](\eta)=\chi(-\eta).
\end{equation}
The branch generators and propagators then satisfy
\begin{equation}
  \cH_F=-\cR_\eta\cH_B\cR_\eta,
  \qquad
  W_F(\tau)=\cR_\eta W_B(\tau)^\dagger\cR_\eta.
  \label{eq:Urelation}
\end{equation}

If $H_1$ has positive eigenvalues, the auxiliary recovery region must be shifted to account for the growing modes.  Define
\begin{equation}
  \lambda_+(H_1)
  :=\max\{0,\lambda_{\max}(H_1)\}.
  \label{eq:positivegrowth}
\end{equation}
For a meeting cut $s$, a safe common recovery boundary for the two branch durations is
\begin{equation}
  p_*(s)=\lambda_+(H_1)\max\{s,T-s\}.
  \label{eq:recoverythreshold}
\end{equation}
This shifted recovery for inhomogeneous or otherwise non-dissipative augmented systems is analyzed in \cite{JinLiuMa2025}.  When $H_1\preceq0$, $p_*(s)=0$ and the usual positive-half-line recovery is recovered.

Let
\begin{equation}
  E|h\rangle=|\phi\rangle\otimes|h\rangle,
  \qquad
  \Pi_{p_*}=\mathbf 1_{\{p>p_*\}},
\end{equation}
and define
\begin{equation}
  \beta(p_*)^2
  =\int_{p_*}^{\infty}e^{-2p}\dd p
  =\frac12e^{-2p_*},
  \qquad
  |\phi_{p_*}\rangle
  =\frac{\Pi_{p_*}|\phi\rangle}{\beta(p_*)}.
\end{equation}
The isometry $J_{p_*}$ appends this normalized recovered warp,
\begin{equation}
  J_{p_*}|h\rangle
  =|\phi_{p_*}\rangle\otimes|h\rangle.
\end{equation}
For any threshold satisfying the recovery condition, Schr\"odingerization gives
\begin{equation}
  \Pi_{p_*}W_B(\tau)E
  =\beta(p_*)J_{p_*}e^{\tau A},
  \qquad
  \Pi_{p_*}W_F(\tau)E
  =\beta(p_*)J_{p_*}e^{\tau A^\dagger}.
  \label{eq:recovery}
\end{equation}

\subsection{Recovering the option value by interference}
\label{sec:coherentinterference}

We now apply the construction to the equation for $w_\ell$ in Section~\ref{sec:green}. The finite-dimensional generator $A_{\rm PG}$ acts on its Fourier coefficients and an additional constant coordinate for the source. The source augmentation generally makes $A_{\rm PG}$ nonnormal even when the unaugmented Fourier generator is diagonal, as in the Black--Scholes model. The vector $z_T$ contains the terminal condition of the backward equation and the source coordinate, while $z_0$ evaluates the solution at the initial log-moneyness $y_0$. Their subscripts refer to calendar time. With $N=2^{n_x}$ Fourier modes, we obtain
\begin{equation}
  w_{\ell,N}(T,y_0)
  =z_0^\dagger e^{T A_{\rm PG}}z_T.
  \label{eq:finitepairedvaluation}
\end{equation}
The Fourier sum includes the negative frequency with index $-N/2$ but not its positive counterpart. The sum may therefore have a nonzero imaginary part even for a real-valued pricing function. We use its real part when calculating the option price. The vectors and generator are given in Appendix~\ref{sec:finitepg}. The following construction holds for any time-independent finite-dimensional generator $A$ and vectors $z_T,z_0$. First, normalize these vectors by
\begin{equation}
  n_T=\norm{z_T},
  \qquad
  n_0=\norm{z_0},
  \qquad
  |\widehat z_T\rangle=\frac{z_T}{n_T},
  \qquad
  |\widehat z_0\rangle=\frac{z_0}{n_0}.
\end{equation}
At calendar-time meeting cut $s$, their enlarged backward and adjoint-forward evolutions are
\begin{equation}
  |\widehat b_s\rangle
  =W_B(T-s)E|\widehat z_T\rangle,
  \qquad
  |\widehat q_s\rangle
  =W_F(s)E|\widehat z_0\rangle.
  \label{eq:branchstates}
\end{equation}
We prepare the backward and adjoint-forward states in superposition, using one qubit to select the evolution. The backward state is propagated for $T-s$ and the adjoint-forward state for $s$. The resulting joint state is
\begin{equation}
  |\Psi(s)\rangle
  =\frac{1}{\sqrt2}
  \left(
    |0\rangle_{\rm fb}|\widehat b_s\rangle
    +|1\rangle_{\rm fb}|\widehat q_s\rangle
  \right).
  \label{eq:coherentstate}
\end{equation}
Figure~\ref{fig:circuitoverview} displays the conditional state preparation and propagation that realize this superposition. As in the Hadamard test \cite{AharonovJonesLandau2009}, measuring the forward--backward qubit in the $X$ basis gives the real part of the overlap between the two states. Hadamard-test readout has also been used to extract individual components of Schr\"odingerized pricing solutions \cite{GuseynovLiuPunVaidya2026}. Here both branches are propagated and the relative phase of their state preparations must be preserved. Restricting the auxiliary measurement to the common recovery region gives
\begin{equation}
  \langle X_{\rm fb}\otimes\Pi_{p_*}\rangle_{\Psi(s)}
  =\operatorname{Re}
  \langle\widehat q_s|\Pi_{p_*}|\widehat b_s\rangle.
  \label{eq:interferenceoverlap}
\end{equation}
Here $X_{\rm fb}$ and $Y_{\rm fb}$ denote Pauli operators on the forward--backward qubit.  The recovery identity \eqref{eq:recovery} determines the overlap exactly.

\begin{theorem}[Interference recovery of finite Feynman--Kac duality]
\label{thm:coherent}
Let $A$ be a time-independent finite-dimensional generator with nonzero endpoint vectors $z_0,z_T$, and let the auxiliary coordinate $p\in\R$ be continuous. Define
\begin{equation}
  \mu_A:=z_0^\dagger e^{TA}z_T.
\end{equation}
For any safe common recovery boundary $p_*(s)$,
\begin{equation}
  \langle X_{\rm fb}\otimes\Pi_{p_*}\rangle_{\Psi(s)}
  =\frac{\beta(p_*)^2}{n_0n_T}\operatorname{Re}\mu_A,
  \label{eq:observable}
\end{equation}
and
\begin{equation}
  \langle Y_{\rm fb}\otimes\Pi_{p_*}\rangle_{\Psi(s)}
  =-\frac{\beta(p_*)^2}{n_0n_T}\operatorname{Im}\mu_A.
  \label{eq:yobservable}
\end{equation}
Consequently, after recovery normalization and restoration of the endpoint norms, the finite pairing is independent of the meeting time.
\end{theorem}

\begin{proof}
By \eqref{eq:recovery},
\begin{align}
&(\Pi_{p_*}W_F(s)E)^\dagger
 (\Pi_{p_*}W_B(T-s)E)\\
&\qquad
=\beta(p_*)^2 e^{sA}e^{(T-s)A}
=\beta(p_*)^2e^{TA}.
\end{align}
Taking its matrix element between the normalized endpoint vectors gives
$\beta(p_*)^2\mu_A/(n_0n_T)$.  Interference measurements of $X_{\rm fb}$ and $Y_{\rm fb}$ return the real part and minus the imaginary part, respectively.
\end{proof}

The recovery threshold \(p_*(s)\) may depend on the meeting time, so even with exact propagation the interference measurement can depend on \(s\). Dividing by \(\beta(p_*(s))^2\) removes this dependence in the continuous auxiliary problem. For the boundary in \eqref{eq:recoverythreshold}, the normalization is largest at $s=T/2$ when $\lambda_+(H_1)>0$. This does not imply that the midpoint minimizes the error on a finite auxiliary grid. For $A=A_{\rm PG}$, the known part of the option price is
\begin{equation}
  V_{\rm known}
  :=B(T)\left[I_\kappa(y_0)+\psi_{\ell,L}(y_0)\right].
\end{equation}
By \eqref{eq:financialreconstruction}, the option price for the Fourier approximation is
\begin{equation}
  V_{\rm fin}^{n_x}
  =
  V_{\rm known}
  +B(T)\frac{n_0n_T}{\beta(p_*)^2}
  \langle X_{\rm fb}\otimes\Pi_{p_*}\rangle.
  \label{eq:quantumpricereconstruction}
\end{equation}
Next, we show how the interference observable can be estimated using a quantum circuit.

\subsection{Circuit construction and readout}
\label{sec:circuit}

The circuit prepares the two initial states in superposition, propagates them to the meeting time as in \eqref{eq:coherentstate}, and measures their interference together with the auxiliary coordinate. With the Fourier-discretized generator fixed, we discretize the auxiliary coordinate following the circuit construction for Schr\"odingerization of Hu et al.~\cite{HuJinLiuZhang2024}.  Let $N_p=2^{n_p}$ and use the same signed computational ordering $m_j\in\mathcal I_{N_p}$.  For a scale parameter $R>0$, define
\begin{equation}
  \Delta p=\frac{2\pi R}{N_p},
  \qquad
  p_j=m_j\Delta p,
  \qquad
  \eta_j=\frac{m_j}{R}.
  \label{eq:finitepgrid}
\end{equation}
The finite warp loaded in the $p$ basis is
\begin{equation}
  \phi_j
  =\frac{e^{-|p_j|}}
  {\left(\sum_{\ell=0}^{N_p-1}e^{-2|p_\ell|}\right)^{1/2}},
  \label{eq:finitewarp}
\end{equation}
and the unitary discrete Fourier transform maps it to the signed $\eta$ register.  For the threshold \eqref{eq:recoverythreshold}, define
\begin{equation}
  \mathcal R_{p_*}
  =\{j:p_j>p_*\},
  \qquad
  \Pi_{p_*}^{(N_p)}
  =\sum_{j\in\mathcal R_{p_*}}|j\rangle\langle j|,
  \qquad
  \beta_\nu^2
  =\sum_{j\in\mathcal R_{p_*}}|\phi_j|^2.
  \label{eq:finitediscreterecovery}
\end{equation}
We use $\beta_\nu^2$ to normalize the prices calculated on the auxiliary grid. The continuous recovery identity \eqref{eq:recovery} does not generally hold exactly on this discrete auxiliary grid. We therefore compare exact finite-$p$ propagation against the parity--Green target separately from the circuit implementation error in Section~\ref{sec:numerics}.

The parity--Green state register contains the $n_x$ signed Fourier-mode qubits and one source qubit.  The basis state with source qubit one and mode label zero is the homogeneous source state; the other source-qubit-one states are inert padding.  Together with the auxiliary and forward--backward registers, the circuit used in the numerical experiments has the following quantum registers:
\begin{table}[H]
\centering
\caption{Logical registers of the parity–Green pricing circuit.}
\label{tab:circuitregisters}
\small
\begin{tabular}{c c l}
\toprule
register & size & role\\
\midrule
$q_{\rm fb}$ & $1$ & backward/adjoint-forward superposition\\
$q_y$ & $n_x$ & signed spatial Fourier mode\\
$q_{\rm src}$ & $1$ & homogeneous source coordinate and padding flag\\
$q_{p/\eta}$ & $n_p$ & finite auxiliary coordinate / Fourier-dual coordinate\\
\bottomrule
\end{tabular}
\end{table}
The logical width is therefore $n_x+n_p+2$.

The controlled state loaders $U_T$ and $U_0$ prepare $|\widehat z_T\rangle$ and $|\widehat z_0\rangle$, respectively, and $U_\phi$ prepares the common finite warp in \eqref{eq:finitewarp}.  The resulting joint input state is
\begin{equation}
  |\Psi_{\rm in}\rangle
  =\frac{1}{\sqrt2}\left(
    |0\rangle_{\rm fb}|\widehat z_T\rangle_{\rm st}|\phi\rangle_p
    +|1\rangle_{\rm fb}|\widehat z_0\rangle_{\rm st}|\phi\rangle_p
  \right).
  \label{eq:circuitinputstate}
\end{equation}

\begin{figure}[H]
\centering
\resizebox{\textwidth}{!}{%
\begin{quantikz}[row sep=0.45cm, column sep=0.30cm]
\lstick{$q_{\rm fb}:|0\rangle$}
  & \gate{H} & \octrl{1} & \ctrl{1} & \qw
  & \octrl{1} & \ctrl{1} & \qw & \gate{H} & \meter{} \\
\lstick{$q_y:|0^{n_x}\rangle$}
  & \qw & \gate[wires=2]{U_T} & \gate[wires=2]{U_0} & \qw
  & \gate[wires=3]{W_B(T-s)} & \gate[wires=3]{W_F(s)} & \qw & \qw & \qw \\
\lstick{$q_{\rm src}:|0\rangle$}
  & \qw & \qw & \qw & \qw
  & \qw & \qw & \qw & \qw & \qw \\
\lstick{$q_{p/\eta}:|0^{n_p}\rangle$}
  & \gate{U_\phi} & \qw & \qw & \gate{\mathcal F_{p\to\eta}}
  & \qw & \qw & \gate{\mathcal F_{\eta\to p}} & \qw & \meter{}
\end{quantikz}%
}
\caption{Forward–backward interference circuit. The controlled loaders prepare the terminal and evaluation data on opposite branches of the forward--backward qubit.  Controlled $W_B(T-s)$ and $W_F(s)$ then propagate these branches on shared state and auxiliary registers, with Fourier transforms between $p$ and $\eta$.  Correlating the final $X_{\rm fb}$ measurement with the auxiliary recovery condition $p>p_*(s)$ gives the interference observable \eqref{eq:observable}. The diagram shows logical operations; the compiled circuit factors common gates and uses branch-controlled corrections. The Quantikz diagram was prepared with assistance from ChatGPT and verified by the authors.}
\label{fig:circuitoverview}
\end{figure}
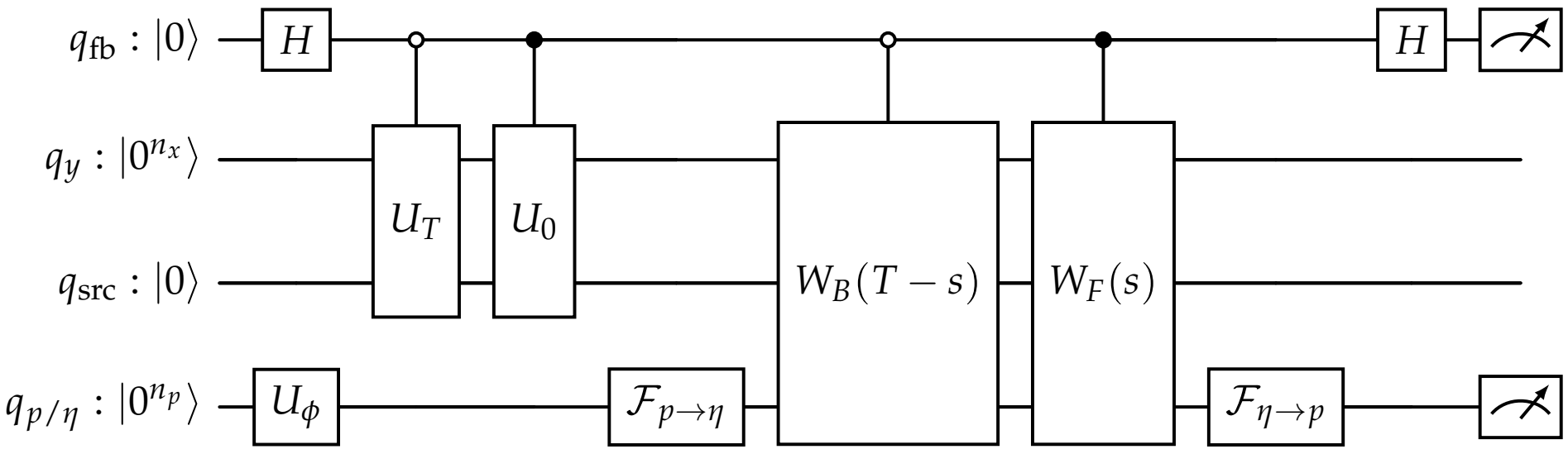

In Figure~\ref{fig:circuitoverview}, $W_B$ implements the backward evolution and $W_F$ the adjoint-forward evolution. The two measurement outcomes give the observable $X_{\rm fb}\otimes\Pi_{p_*}^{(N_p)}$. The source augmentation makes $H_1$ generally indefinite, so the recovery threshold must account for its positive eigenvalues. Let $|s\rangle$ denote the homogeneous source basis state and write the source column in \eqref{eq:pgfinitegenerator} as the unnormalized vector $|g\rangle$.  If
\begin{equation}
  A_{\rm PG}=H_1-iH_2,
\end{equation}
then on the active subspace
\begin{align}
  H_1
  &=H_{1,D}
    +\frac12\left(|g\rangle\langle s|+|s\rangle\langle g|\right),\\
  H_2
  &=H_{2,D}
    +\frac{i}{2}\left(|g\rangle\langle s|-|s\rangle\langle g|\right),
  \label{eq:pgstructuredH}
\end{align}
with
\begin{equation}
  H_{1,D}(k_n)=-\alpha k_n^2,
  \qquad
  H_{2,D}(k_n)=\alpha k_n.
  \label{eq:pgdiagonalH}
\end{equation}
The diagonal terms are phase polynomials in the signed Fourier-mode label and, after Schr\"odingerization, in $\eta$.  A state preparation
\begin{equation}
  U_g|0^{n_x}\rangle=\frac{|g\rangle}{\norm{g}}
\end{equation}
maps the rank-one source coupling to a two-level interaction between the prepared source direction and $|s\rangle$.  The Hermitian and skew-Hermitian source pieces then reduce to controlled $X$- and $Y$-rotations.  No dense matrix-to-Pauli decomposition is used.

For one fixed $\eta$, write the backward sign as $\varepsilon=+1$ and the adjoint-forward sign as $\varepsilon=-1$.  The three noncommuting pieces of \eqref{eq:HBHF} are then
\begin{align}
  H_D^{(\varepsilon)}(\eta)
  &=\eta H_{1,D}+\varepsilon H_{2,D},\\
  H_X(\eta)
  &=\frac{\eta}{2}\left(|g\rangle\langle s|+|s\rangle\langle g|\right),\\
  H_Y^{(\varepsilon)}
  &=\varepsilon\frac{i}{2}\left(|g\rangle\langle s|-|s\rangle\langle g|\right).
  \label{eq:threehamiltonianpieces}
\end{align}
For brevity write these as $H_D,H_X,H_Y$ on each branch.  With $M=4$ steps and $\delta=1/M$, the reported circuit uses the symmetric second-order product formula \cite{Suzuki1990}
\begin{equation}
  S_2(\delta)
  =
  e^{-i\delta H_D/2}
  e^{-i\delta H_X/2}
  e^{-i\delta H_Y}
  e^{-i\delta H_X/2}
  e^{-i\delta H_D/2},
  \qquad
  S_2(\delta)^M.
  \label{eq:suzukisplit}
\end{equation}
The branch-dependent physical durations are included in the corresponding Hamiltonian coefficients.

After the inverse transform to the $p$ basis, the auxiliary outcome is used only to test membership in $\mathcal R_{p_*}$.  The statevector calculations evaluate
\begin{equation}
  m_X
  =\left\langle
    X_{\rm fb}\otimes\Pi_{p_*}^{(N_p)}
  \right\rangle
\end{equation}
exactly for the compiled Qrisp circuit \cite{SeidelQrisp2024}.  On shot-based hardware, measure $q_{\rm fb}$ in the $X$ basis and the auxiliary register in the $p$ basis.  If $z_k\in\{-1,+1\}$ is the $X_{\rm fb}$ outcome and
\begin{equation}
  r_k=\mathbf 1_{\{p_k>p_*\}},
\end{equation}
then for $N_{\rm shot}$ repetitions
\begin{equation}
  \widehat m_X
  =\frac1{N_{\rm shot}}\sum_{k=1}^{N_{\rm shot}}z_kr_k,
  \qquad
  \E[\widehat m_X]
  =m_X.
  \label{eq:shotestimator}
\end{equation}
Write $\nu=(n_x,n_p,R)$ for the spatial--auxiliary representation. The option price corresponding to \eqref{eq:quantumpricereconstruction} is
\begin{equation}
  V_Q^\nu
  =
  V_{\rm known}
  +B(T)\frac{n_0n_T}{\beta_\nu^2}m_X.
  \label{eq:qrisppriceformula}
\end{equation}
The numerical experiments below use statevector simulations to study errors in the pricing method. We do not study the statistical errors due to a finite number of measurements.

\section{Numerical results}
\label{sec:numerics}

OpenAI's ChatGPT (model families 5 and 6) was used in developing and testing the numerical implementations. We test the pricing method of Section~\ref{sec:quantum} for a European put under Black--Scholes dynamics with parameters
\begin{equation}
  x_0=K=100,
  \qquad
  r=0.05,
  \qquad
  \sigma=0.20,
  \qquad
  T=1,
  \label{eq:bsbenchmark}
\end{equation}
for which the analytic Black--Scholes put value \cites{BlackScholes1973,Merton1973} is
\begin{equation}
  V_{\rm BS}=5.5735260223.
  \label{eq:bsanalytic}
\end{equation}
We fix $L=1.67$, $\ell^2=0.05$, and $\gamma=1$ throughout the experiments. The spatial and auxiliary grids are specified by $\nu=(n_x,n_p,R)$.

To determine where the pricing errors arise, we calculate the option price in three ways. The value $V_Q^\nu$ is obtained from statevector simulation of the compiled Qrisp circuit. The value $V_{xp}^\nu$ is obtained by direct exponentiation of the Hamiltonians on the same finite spatial and auxiliary grids, using identical endpoint states and recovery rules. Finally, $V_{\rm fin}^{n_x}$ is obtained by exponentiating the Fourier-discretized generator directly. We compare these values with the analytic Black--Scholes price. We consider the following three associated errors:
\begin{equation}
  \epsilon_{\rm impl}=|V_Q^\nu-V_{xp}^\nu|,
  \qquad
  \epsilon_{\rm aux}=|V_{xp}^\nu-V_{\rm fin}^{n_x}|,
  \qquad
  \epsilon_{\rm repr}=|V_{\rm fin}^{n_x}-V_{\rm BS}|.
  \label{eq:numericalerrors}
\end{equation}
These are the errors due to the circuit, the discretization of the auxiliary coordinate, and the approximation of the original pricing equation on the finite Fourier grid, respectively.

The auxiliary grid is given by \eqref{eq:finitepgrid}. For every meeting cut, the recovery threshold is calculated from \eqref{eq:recoverythreshold}, and the finite normalization $\beta_\nu^2$ is given by \eqref{eq:finitediscreterecovery}.

When studying convergence, it is essential that the spatial and auxiliary grids are refined together. In the $p$-space form of Schr\"odingerization, eigenvalues of $H_1$ act as characteristic transport speeds in the auxiliary coordinate.  Adding one spatial qubit doubles the largest resolved Fourier frequency, while the diffusive contribution $H_{1,D}=-\alpha k^2$ is quadratic in that frequency.  Its largest auxiliary transport distance therefore grows by a factor four.  We increase $R$ by four.  Two additional auxiliary qubits preserve the existing $p$-mesh spacing over the four-times-wider interval, while a third halves $\Delta p$ together with the spatial mesh. This suggests the recursive refinement equations
\begin{equation}
  R_{n_x+1}=4R_{n_x},
  \qquad
  n_p(n_x+1)=n_p(n_x)+3.
  \label{eq:jointrefinementrule}
\end{equation}
Starting from $(n_x,n_p,R)=(4,6,1.5)$ gives the corresponding sequence
\begin{equation}
  (4,6,1.5)
  \;\longrightarrow\;
  (5,9,6)
  \;\longrightarrow\;
  (6,12,24).
  \label{eq:jointrefinement}
\end{equation}

\subsection{Meeting-time invariance}

We first test whether the calculated option price depends on the meeting time, as discussed in \eqref{eq:defect}. We fix the spatial and auxiliary grids at $(n_x,n_p,R)=(4,6,1.5)$ and vary the meeting time. The exact solution of the Fourier pricing equation gives the same price for every meeting time:
\[
  V_{\rm fin}=5.5755006138.
\]
On the auxiliary grid we measure the change in price relative to $s=0$ by
\begin{equation}
  \Delta_{xp}(s)
  =\left|V_{xp}(s)-V_{xp}(0)\right|.
  \label{eq:meetingdefectnumeric}
\end{equation}
This tests the meeting-time invariance implied by the semigroup property. Pricing accuracy is assessed separately against the Black--Scholes price.

\begin{table}[H]
\centering
\caption{Option prices at different meeting times on fixed spatial and auxiliary grids. The circuit error $\epsilon_{\rm impl}=|V_Q-V_{xp}|$ is measured against direct solution on the same grids. $\Delta_{xp}$ measures the change in $V_{xp}$ relative to $s=0$.}
\label{tab:bssweep}
\small
\begin{tabular}{c r r r r}
\toprule
$s/T$ & $V_Q(s)$ & $V_{xp}(s)$ & $\epsilon_{\rm impl}$ & $\Delta_{xp}(s)$\\
\midrule
0    & 5.600257 & 5.601671 & $1.41\times10^{-3}$ & $0$\\
0.25 & 5.623613 & 5.624207 & $5.94\times10^{-4}$ & $2.25\times10^{-2}$\\
0.50 & 5.630073 & 5.630400 & $3.27\times10^{-4}$ & $2.87\times10^{-2}$\\
0.75 & 5.624246 & 5.624924 & $6.78\times10^{-4}$ & $2.33\times10^{-2}$\\
1    & 5.600301 & 5.601683 & $1.38\times10^{-3}$ & $1.18\times10^{-5}$\\
\bottomrule
\end{tabular}
\end{table}

The direct finite-auxiliary price increases from $5.601671$ at $s=0$ to $5.630400$ at $s=T/2$, then decreases to $5.601683$ at $s=T$. The endpoint prices agree within $1.2\times10^{-5}$, while the midpoint differs from the initial value by $2.87\times10^{-2}$. The Qrisp prices remain within $1.5\times10^{-3}$ of the direct finite-auxiliary calculation at every meeting time. The variation with meeting time is thus mainly due to discretizing the auxiliary coordinate. The error due to the circuit is smallest when the two solutions meet halfway, whereas the auxiliary discretization error is largest there. Meeting halfway therefore need not give the most accurate option price.

\subsection{Convergence as the grids are refined}

Next, we examine the convergence of the option price as the grids are refined. The meeting time is fixed at $s=T/2$. The results are displayed in Table \ref{tab:fullhierarchy}.

\begin{table}[H]
\centering
\caption{Option prices as the spatial and auxiliary grids are refined. Each Qrisp price is compared with direct solution on the same grids, with the exact solution of the Fourier pricing equation without the auxiliary coordinate, and with the Black--Scholes price, in the order specified by \eqref{eq:numericalerrors}.}
\label{tab:fullhierarchy}
\small
\resizebox{\textwidth}{!}{%
\begin{tabular}{c c c r r r r r r}
\toprule
$n_x$ & $n_p$ & $R$ & $V_Q$ & $V_{xp}$ & $V_{\rm fin}$ & $\epsilon_{\rm impl}$ & $\epsilon_{\rm aux}$ & $\epsilon_{\rm repr}$\\
\midrule
4 & 6  & 1.5  & 5.630073 & 5.630400 & 5.575501 & $3.27\times10^{-4}$ & $5.49\times10^{-2}$ & $1.97\times10^{-3}$\\
5 & 9  & 6    & 5.593407 & 5.593887 & 5.573526 & $4.79\times10^{-4}$ & $2.04\times10^{-2}$ & $3.21\times10^{-10}$\\
6 & 12 & 24   & 5.577998 & 5.578526 & 5.573526 & $5.28\times10^{-4}$ & $5.00\times10^{-3}$ & $<10^{-15}$\\
\bottomrule
\end{tabular}%
}
\end{table}

The finite Fourier price converges rapidly to the Black--Scholes value. Its error decreases from $1.97\times10^{-3}$ with 16 spatial modes to $3.21\times10^{-10}$ with 32 modes. From 16 to 64 spatial modes, the auxiliary discretization error decreases from $5.49\times10^{-2}$ to $5.00\times10^{-3}$, while the difference between Qrisp and direct finite-auxiliary propagation remains below $5.3\times10^{-4}$. At the finest resolution, the Qrisp price differs from Black--Scholes by $4.47\times10^{-3}$. The auxiliary discretization accounts for most of the remaining pricing error. The exponential warp used here has a kink at the origin; smoother initializations have been developed to improve the precision dependence of Schr\"odingerization \cite{JinLiuMaPengYu2025}. Appendix~\ref{app:implementationcontrol} examines the errors due to the product formula and the numerical evaluation of the circuit separately.

For the put, the two contributions to the option price obtained from the finest Fourier approximation are
\[
  V_{\rm fin}=V_{\rm known}+B(T)\operatorname{Re}\mu_A
  \simeq 8.00649046-2.43296444=5.57352602.
\]
In this example the quantum circuit calculates a negative correction to the analytically known part of the price.

\section*{Acknowledgments}
The authors are grateful to Mattias Bertolino for fruitful discussions on Schr\"odingerisation.

\section*{Data Availability}
The numerical values reported in the experiments are provided in the manuscript. The code is available upon request.

\section*{Conflicts of Interest}
The authors confirm that there are no conflicts of interest.

\section*{AI Use Disclosure}
OpenAI's ChatGPT (GPT-5 and GPT-6 model families) was used to explore mathematical formulations, examine theoretical arguments, synthesize literature, develop and test numerical implementations, prepare the circuit diagram, and prepare and revise the manuscript. The authors directed the work and critically reviewed and verified the AI output. The reported numerical results were checked by the comparisons described in Section~\ref{sec:numerics} and Appendix~\ref{app:implementationcontrol}. The authors take full responsibility for the scientific content of the manuscript.

\appendix

\section{Constant-volatility control of the Green split}
\label{app:greencontrol}

For constant volatility $\alpha=\sigma^2/2$, define $q_n=k_n^2+ik_n$.  The zero mode is
\begin{equation}
  \widehat w_{\ell,0}(\tau)=\frac{\alpha\tau}{2L},
\end{equation}
and the nonzero residual modes in Proposition~\ref{prop:green} are
\begin{equation}
  \widehat w_{\ell,n}(\tau)
  =\frac{e^{-\ell^2k_n^2}-e^{-\alpha q_n\tau}}
  {2Lq_n},
  \qquad n\ne0.
  \label{eq:localizedBSmodes}
\end{equation}
For \(\tau>0\), the residual Fourier coefficients decay exponentially with frequency. The Green lift accounts for the algebraically decaying coefficients of the payoff kink. These formulas provide an independent check of the finite Fourier valuation.

To calculate the option price we evaluate the full Green lift separately. With $u=y\bmod 2L\in[0,2L)$, the mean-zero periodic solution of $\mathcal B\psi=\frac{1}{2L}-\delta_0$ is
\[
  G_L(y)=\frac{e^u}{e^{2L}-1}-\frac{u}{2L}+\frac{L-1}{2L}.
\]
Consequently,
\[
  \psi_{\ell,L}(y)=G_L(y)-2\operatorname{Re}
  \sum_{n=1}^{\infty}\frac{e^{-\ell^2 k_n^2}e^{ik_ny}}{2Lq_n}.
\]
The implementation truncates the Gaussian correction at
\[
  n_{\max}=\max\{8,\lceil (L/\pi)\sqrt{-\log(10^{-14})/\ell^2}\rceil+4\}.
\]
We approximate $w_\ell$ using $N$ Fourier modes.

\section{The finite parity--Green target}
\label{sec:finitepg}
For the purpose of conducting numerical experiments, we restrict our attention to the constant volatility case, that is, $\alpha=\sigma^2/2$ is constant. Now, let
\begin{equation}
  N=2^{n_x},
  \qquad
  \mathcal I_N=
  \{0,1,\ldots,N/2-1,-N/2,\ldots,-1\},
  \label{eq:signedmodes}
\end{equation}
in the signed computational ordering, and retain the modes $k_n=\pi n/L$ for $n\in\mathcal I_N$.  The Fourier approximation of a field is represented by the vector of coefficients multiplied by $\sqrt N$; with this convention, evaluation at $y_0$ is the Euclidean pairing with
\begin{equation}
  e_{y_0,n}=\frac{e^{-ik_ny_0}}{\sqrt N},
  \qquad n\in\mathcal I_N.
  \label{eq:evaluationvector}
\end{equation}
After Fourier truncation, the initial Dirac measure in Section~\ref{sec:fk} is represented by the normalized evaluation vector $e_{y_0}$.

To homogenize the localized source, choose a positive source scale $\gamma$ and append one coordinate, as in the treatment of inhomogeneous systems in \cite{JinLiuMa2025}.  We will use $\gamma=1$.  Define
\begin{equation}
  z_T=
  \begin{pmatrix}
    -\sqrt N\,(\widehat\psi_{\ell,L,n})_{n\in\mathcal I_N}\\
    \gamma\\
    0_{N-1}
  \end{pmatrix},
  \qquad
  z_0=
  \begin{pmatrix}
    (e^{-ik_ny_0}/\sqrt N)_{n\in\mathcal I_N}\\
    0\\
    0_{N-1}
  \end{pmatrix}
  \in\C^{2N}.
  \label{eq:pgendpointvectors}
\end{equation}
Here $0_{N-1}$ denotes the $(N-1)$-component zero vector.  The first $N$ entries are Fourier modes, entry $N$ is the homogeneous source coordinate, and the remaining $N-1$ entries are inert padding.  For finite vectors and matrices, $\dagger$ denotes conjugate transpose and $u^\dagger v$ is the standard complex Euclidean inner product.  The notation $z_T$ refers to the calendar-time terminal data, which is the initial condition at $\tau=0$; $z_0$ is the calendar-time initial evaluation functional.

On the active $(N+1)$-dimensional subspace define
\begin{equation}
  A_{\rm PG}^{\rm act}
  =
  \begin{pmatrix}
    D & g\\
    0 & 0
  \end{pmatrix},
  \qquad
  D_{nn}=-\alpha(k_n^2+ik_n),
  \qquad
  g_n=\frac{\alpha\sqrt N}{2L\gamma}e^{-\ell^2k_n^2}.
  \label{eq:pgfinitegenerator}
\end{equation}
The augmented generator is
\begin{equation}
  A_{\rm PG}=A_{\rm PG}^{\rm act}\oplus0_{N-1}.
  \label{eq:pgpaddedgenerator}
\end{equation}
The finite residual evaluation is therefore
\begin{equation}
  w_{\ell,N}(T,y_0)
  =z_0^\dagger e^{TA_{\rm PG}}z_T.
  \label{eq:finitepgpairing}
\end{equation}
At a calendar-time meeting cut $s$, define
\begin{equation}
  b_s^{(N)}=e^{(T-s)A_{\rm PG}}z_T,
  \qquad
  q_s^{(N)}=e^{sA_{\rm PG}^\dagger}z_0.
  \label{eq:finitepgbranches}
\end{equation}
Then
\begin{equation}
  (q_s^{(N)})^\dagger b_s^{(N)}
  =z_0^\dagger e^{sA_{\rm PG}}e^{(T-s)A_{\rm PG}}z_T
  =w_{\ell,N}(T,y_0),
  \label{eq:finitepgcomposition}
\end{equation}
which is the finite Hilbert-space analog of the classical dual pairing in \eqref{eq:dualpairing}.  The parity and Green transformations preserve the financial reconstruction, whereas the finite Fourier truncation introduces the representation error tested separately in Section~\ref{sec:numerics}.  Combining \eqref{eq:financialreconstruction} and \eqref{eq:finitepgpairing} gives the exact finite target price
\begin{equation}
  V_{\rm fin}^{n_x}
  =
  V_{\rm known}
  +B(T)\operatorname{Re}\!\left(
    z_0^\dagger e^{TA_{\rm PG}}z_T
  \right),
  \qquad
  V_{\rm known}
  :=B(T)\left[I_\kappa(y_0)+\psi_{\ell,L}(y_0)\right].
  \label{eq:finiteprice}
\end{equation}

\section{Accuracy of the product formula}
\label{app:implementationcontrol}

To examine the accuracy of the product formula independently of the quantum circuit, we calculate the two solutions by direct multiplication of the matrix exponentials in \eqref{eq:suzukisplit}. We use the same spatial and auxiliary grids, initial states, propagation times and recovery rule as in the circuit. Let $V_{S_2,M}$ denote the resulting option price after $M$ product steps. Then $|V_{S_2,M}-V_{xp}|$ measures the pricing error due to the product formula, while $|V_Q-V_{S_2,M}|$ measures the difference between the circuit price and the price obtained from that product.

\begin{table}[H]
\centering
\caption{Option prices at $s=T/2$ obtained from the circuit, the four-step product and exact propagation on the auxiliary grid.}
\small
\begin{tabular}{c c c r r r}
\toprule
$n_x$ & $n_p$ & $R$ & $V_Q$ & $V_{S_2,4}$ & $V_{xp}$\\
\midrule
4 & 6 & 1.5 & 5.630073 & 5.630085 & 5.630400\\
5 & 9 & 6   & 5.593407 & 5.593396 & 5.593887\\
6 & 12 & 24 & 5.577998 & 5.577996 & 5.578526\\
\bottomrule
\end{tabular}
\end{table}

For $n_x=4,5$ we evaluate the compiled circuits in single precision using Qrisp and in double precision using Qiskit. The single-precision prices differ from the direct product by $1.12\times10^{-5}$ and $1.18\times10^{-5}$, respectively. In double precision, both differences are below $5\times10^{-13}$. Numerical precision thus accounts for the differences between the circuit prices and the direct product on these two grids.

\begin{table}[H]
\centering
\caption{Product-formula step refinement at fixed $(n_x,n_p,R)=(6,12,24)$ and $s=T/2$, with exact same-grid value $V_{xp}=5.5785256768$.}
\small
\begin{tabular}{r r r}
\toprule
$M$ & $V_{S_2,M}$ & $|V_{S_2,M}-V_{xp}|$\\
\midrule
4  & 5.57799573 & $5.30\times10^{-4}$\\
8  & 5.57841309 & $1.13\times10^{-4}$\\
16 & 5.57850733 & $1.83\times10^{-5}$\\
32 & 5.57852139 & $4.28\times10^{-6}$\\
\bottomrule
\end{tabular}
\end{table}

Increasing the number of product steps reduces the pricing error while keeping both grids fixed.

\end{document}